\documentclass[aps,prb,reprint,superscriptaddress,floatfix,longbibliography,amsmath,amssymb]{revtex4-2}

\usepackage[utf8]{inputenc}
\usepackage{graphicx}
\usepackage{dcolumn}
\usepackage{booktabs}
\usepackage[colorlinks=true,linkcolor=blue,anchorcolor=blue,citecolor=blue,filecolor=blue,urlcolor=blue]{hyperref}

\DeclareUnicodeCharacter{2212}{-}
\newcommand{\figref}[1]{Fig.~\ref{#1}}



\begin{document}

\title{Thickness dependence of helicity twisting and the Hopf index in Fe$_3$Sn$_2$ skyrmion tubes and half-hopfions}

\author{Y.~P. Zhang}
\affiliation{School of Materials and Physics, China University of Mining and Technology, Xuzhou 221116, China}

\author{Z.~H. Tao}
\email{zehua.tao@cjlu.edu.cn}
\affiliation{College of Science, China Jiliang University, Hangzhou 310018, China}

\author{E. Padr\'on-Hern\'andez}
\email{eduardo.hernandez@ufpe.br}
\affiliation{Departamento de F\'isica, Universidade Federal de Pernambuco, Recife, PE 50670-901, Brazil}

\author{H.~M. Dong}
\email{hmdong@cumt.edu.cn}
\affiliation{School of Materials and Physics, China University of Mining and Technology, Xuzhou 221116, China}

\begin{abstract}
We investigate the thickness dependence of the magnetization in Fe$_3$Sn$_2$ nanodisks using micromagnetic simulations and a variational theoretical model without a Dzyaloshinskii--Moriya interaction (DMI). For disks of radius $R=200$~nm, the simulations yield meron tubes, skyrmion tubes, nested $3\pi$- and $2\pi$-like tubes, Type-I magnetic bubbles, and strongly twisted tubes with a half-hopfion-like structure. The evaluated Hopf index $|Q_{\mathrm{H}}|$ reaches its largest value on the sampled field--thickness grid at $t_N=90$~nm. We describe a twisting isolated skyrmion tube by its surface-to-midplane twist $\varphi$ and a radial profile parameter $p$. Our theoretical variational model yields two limiting thickness laws for the optimal surface-to-midplane helicity twist. In thin disks, the surface--volume magnetostatic coupling competes with the exchange cost of twisting, giving $\varphi^*\propto t_N^3$. In thick disks, the surface driving coefficient approaches a constant, whereas the quadratic volume-charge cost of a fixed small twist grows linearly with thickness. For a positive limiting surface driving coefficient, this balance gives $\varphi^*\propto t_N^{-1}$. The perpendicular field couples to the radial profile through the Zeeman energy and changes the model wall radius $L=2^{-1/p}R$. For the axisymmetric skyrmion tube, the Hopf index $Q_{\mathrm{H}}$ equals the unwrapped helicity difference between the two faces divided by $2\pi$. Its magnitude reaches $|Q_{\mathrm{H}}|=1/2$ in the fully twisted half-hopfion limit, with oppositely directed N\'eel caps.
\end{abstract}

\maketitle

\section{Introduction}

Magnetic topological structures such as magnetic skyrmions are among the most promising information carriers for next-generation high-density, low-power spintronic devices, owing to their nanoscale size, topological stability, and low-energy manipulation~\cite{Sisodia2022, Zhang2015, Zazvorka2019, Prychynenko2018, Song2020, wangXD2026}. Traditional magnetic methods that rely on two-dimensional (2D) textures and technologies have inherent limitations in device design. As a result, investigating three-dimensional (3D) magnetic structures is essential to increase data storage density, enhance energy efficiency, and enable new computing paradigms~\cite{Gubbiotti2025}. 3D topological textures are not simple stacks of 2D textures along the third dimension; they exhibit complex intertwining in 3D space~\cite{Brearton2022}. This complexity gives rise to exotic structures and dynamics, such as vortex rings, hopfions, and half-hopfions~\cite{Papanicolaou1991, Cooper1999, Sutcliffe2007, Lemesh2018, luDynamical2026}. In systems with broken inversion symmetry, the chiral Dzyaloshinskii--Moriya interaction (DMI) induces noncollinear spin arrangements and stabilizes a variety of complex 3D topological structures~\cite{Bode2007, Wiesendanger2016, Fert2017, Jiang2017, Vedmedenko2007, Ryu2013}; the sign of the DMI additionally fixes the chirality of these textures. We have shown that spatially engineered magnetic anisotropy can stabilize skyrmion and meron spin textures in magnetic nanodisks even without DMI \cite{wang2026a}. By contrast, centrosymmetric systems such as Fe$_3$Sn$_2$ can stabilize 3D topological structures without DMI, relying instead on magnetic dipolar interactions. Because the resulting textures have no preferred chirality, their topological ground states are multiply degenerate~\cite{Wu2022}, which greatly enlarges the tunable parameter space of their topological states~\cite{Kovacs2025}. Fe$_3$Sn$_2$ is a kagome-type ferromagnet with a high Curie temperature of $T_{\text{C}}=640$~K, enabling it to host various topological structures, thereby facilitating its application in room-temperature spintronic devices~\cite{hou2017}.

A series of studies on topological states under geometrical confinement has recently been carried out in Fe$_3$Sn$_2$. Temperature-tunable uniaxial anisotropy enables a temperature-driven switching between vortex states and stripe domains at zero magnetic field~\cite{Wu2022}. A magnetic field applied parallel to the anisotropy axis stabilizes Type-I magnetic bubbles, while Type-II bubbles appear when the field is tilted away from this axis, so the field acts as a switch between the two topological states~\cite{Chen2021, Kong2023, Wu2021a}. Pulsed currents can modulate the skyrmion number in confined nanostripes~\cite{Jiang2023}, and in-plane currents allow highly reversible writing and deleting of skyrmions confined in nanostructured cuboids~\cite{Hou2023}. Optical excitation can additionally control the helicity of the surfaces of Type-I bubbles~\cite{Kovacs2025}. These rich control characteristics have established Fe$_3$Sn$_2$ as a prominent platform for 3D spintronic devices~\cite{Wu2021b, Wei2021}. However, complex 3D topological structures pose two challenges: the difficulty of precisely resolving the magnetization deep inside a 3D material~\cite{Tang2020, Tang2021}, and the limited availability of samples for systematic study owing to demanding fabrication conditions~\cite{Tang2021}. As a result, the joint control of 3D topological states by geometric thickness and magnetic field remains unclear.

In this work, we map the relaxed textures as functions of thickness and perpendicular field, examine how magnetostatic and exchange energies select the helicity of an isolated tube, and identify 3D topological states: meron tubes, skyrmion tubes, nested $3\pi$- and $2\pi$-like tubes, Type-I magnetic bubbles, and strongly twisted tubes with a half-hopfion-like structure. For the helicity twisting (N\'eelization) of these 3D hybrid skyrmions, we establish a two-parameter analytical model that captures twist thickness and field control in a DMI-free system driven by strong magnetic dipolar interactions. We compare the model with the simulated thickness dependence at matched fields and distinguish the limiting behavior of the trial family from the trend over the sampled thickness interval. Our results reveal the mechanism by which thickness and field control the Bloch-to-N\'eel twisting of dipolar skyrmion tubes, especially for realizing half-hopfions, and provide a practical method for twisting dipolar skyrmions, thereby facilitating the development of multistate spintronic devices based on 3D skyrmions.

\section{Theory and Simulations}

\subsection{Micromagnetic simulations}

We describe the magnetization distribution inside the Fe$_3$Sn$_2$ nanodisk within Landau--Lifshitz--Gilbert (LLG) micromagnetic theory, treating the magnetization as a continuous field $\boldsymbol{M}=M_s\boldsymbol{m}$, where $M_s$ is the saturation magnetization and $\boldsymbol{m}$ is the normalized unit magnetization vector ($|\boldsymbol{m}|=1$). The total free energy of the system,
\begin{equation}
E_{\mathrm{tot}}=E_{\mathrm{ex}}+E_{\mathrm{ani}}+E_{\mathrm{dem}}+E_{\mathrm{Zee}}+E_{\mathrm{th}},
\label{eq:E-tot}
\end{equation}
comprises the Heisenberg exchange energy $E_{\mathrm{ex}}$, the magnetic anisotropy energy $E_{\mathrm{ani}}$, the demagnetization energy $E_{\mathrm{dem}}$ arising from magnetic dipolar interactions, the Zeeman energy $E_{\mathrm{Zee}}$, and the thermal fluctuation energy $E_{\mathrm{th}}$. Variational differentiation of the free energy yields the effective field~\cite{dong2023}
\begin{equation}
\boldsymbol{H}_{\mathrm{eff}}=\frac{-1}{\mu_0 M_s}\,\frac{\delta E_{\mathrm{tot}}}{\delta \boldsymbol{m}},
\label{eq:Heff}
\end{equation}
where $\mu_0$ is the vacuum permeability. In equilibrium, the torque exerted by the effective field on the magnetization vanishes, and $\boldsymbol{m}$ is parallel to the local effective field; a stationary configuration satisfies $\boldsymbol{H}_{\mathrm{eff}}\times\boldsymbol{M}=0$. Under an applied field, the magnetic moments precess continuously, and the magnetization evolves according to the LLG equation~\cite{wangGeometric2026}
\begin{equation}
(1+\alpha^2)\,\frac{\partial \boldsymbol{M}}{\partial t}
=-\gamma\,\boldsymbol{M}\times\boldsymbol{H}_{\mathrm{eff}}
-\frac{\gamma\alpha}{M_s}\,\boldsymbol{M}\times\left(\boldsymbol{M}\times\boldsymbol{H}_{\mathrm{eff}}\right),
\label{eq:LLG}
\end{equation}
where $\alpha$ is the damping constant and $\gamma$ is the gyromagnetic ratio. Experiments show that Fe$_3$Sn$_2$ stabilizes skyrmions at room temperature~\cite{Hou2018} with radii of roughly 100--150~nm~\cite{Tang2021}; we therefore simulate nanodisks of radius $R=200$~nm at $T=300$~K and scan the disk thickness $t_N$ in the $z$-direction and the out-of-plane magnetic field $B$. The simulation parameters and methods are detailed in Appendix~\ref{app:sim}.

\subsection{Twisted-skyrmion model}

\label{sec:model}
Owing to magnetic dipolar interactions, Type-I magnetic bubbles are ubiquitous in Fe$_3$Sn$_2$ nanodisks under a field applied parallel to the anisotropy axis~\cite{Kong2023}. In such a bubble, the midplane hosts a Bloch-type skyrmion; away from the midplane, the helicity rotates continuously toward the top and bottom surfaces, where the texture becomes N\'eel-type, so that the bubble forms a 3D hybrid skyrmion and a half-hopfion~\cite{Kong2023, Schlomann1973, vanderLaan2021}. A Type-I bubble can have a Bloch-like midplane and oppositely canted surface walls. Fully developed Néel caps define the limiting configuration of our variational family. This Bloch-to-N\'eel twisting along the thickness endows the tube with a nonzero Hopf index and makes it topologically nontrivial in three dimensions~\cite{Parker2024}; the degree of twisting also influences its dynamical behavior~\cite{Lemesh2018}. Previous studies showed that the volume of such 3D structures shrinks continuously as the applied field increases~\cite{Tang2021}, and that 3D skyrmions formed at different thicknesses adopt different morphologies~\cite{Wu2022}.

To study how thickness and magnetic field control this helicity twisting, we model a single 3D skyrmion tube in a nanodisk of radius $R$ and thickness $t_N=2c$. We use cylindrical coordinates $(r,\psi,z)$ with the disk midplane at $z=0$ and the surfaces at $z=\pm c$, and write the magnetization as $\boldsymbol{m}=(m_r,m_\psi,m_z)$. The in-plane azimuthal angle $\Phi$ of the magnetization is composed of the spatial azimuthal angle $\psi$ and a deflection angle $\phi(z)$ of the in-plane projection $\boldsymbol{m}'$ relative to $\psi$,
\begin{equation}
\Phi=\psi+\phi(z),
\label{eq:Phi}
\end{equation}
whose geometric meaning is illustrated in \figref{fig:angle_change} in Appendix~\ref{app:energy}. We take the midplane to be a Bloch-type skyrmion and the two surfaces to be twisted toward N\'eel-type caps, so that
\begin{equation}
\phi(z)=\sigma\left[\frac{\pi}{2}-\varphi\sin\left(\frac{\pi z}{2c}\right)\right],
\label{eq:phi-profile}
\end{equation}
where $\sigma=\pm1$ denotes the left- or right-handedness of the central Bloch skyrmion and $\varphi\in[0,\pi/2]$ is the surface-to-midplane twist amplitude; $\varphi\approx0$ means no twisting from the midplane to the faces, whereas $\varphi=\pi/2$ corresponds to fully N\'eel-type caps at both surfaces. The angle $\phi(z)$ is itself the skyrmion helicity: Bloch-type skyrmions have helicity $\pm\pi/2$, whereas N\'eel-type skyrmions have helicity $0$ or $\pi$~\cite{vanderLaan2021}. Thus the midplane helicity is $\pm\pi/2$, and the twist grows toward both ends, reaching its maximum at the surfaces. The parameter $\varphi$ characterizes the twisting amplitude of the surface relative to the central Bloch layer: $\varphi\approx 0$ means no twisting from the midplane to the surfaces, while $\varphi=\pi/2$ refers to complete twisting into N\'eel-type skyrmions.

In the radial direction, the $z$ component of the magnetization flips by $180^\circ$ between $r=0$ and $r=R$. The radial profile is
\begin{equation}
\Theta(r)=\pi+\pi\left(\frac{r}{R}\right)^p, \qquad p>0.
\label{eq:Theta}
\end{equation}
Consequently,
\begin{equation}
m_z(r)=\cos\Theta(r) = -\cos\left[\pi\left(\frac rR\right)^p\right].
\label{eq:mz-profile}
\end{equation}
The domain wall is defined by $m_z(L)=0$, which gives
\begin{equation}
\pi\left(\frac LR\right)^p=\frac{\pi}{2}, \qquad L=2^{-1/p}R.
\label{eq:L-p}
\end{equation}
Within the adopted profile, $m_z(0)=-1$ and $m_z(R)=+1$ for $\Theta\in[\pi,2\pi]$~\cite{Kong2023}. The parameter $p$ controls both the domain-wall radius and the radial width of the reversal. The relation between $p$ and the external field is therefore a property of the variational ansatz, not a universal relation for all skyrmion tubes. Combining the radial profile of Eq.~\eqref{eq:Theta} with the axial twist of Eq.~\eqref{eq:phi-profile} yields the full magnetization distribution
\begin{equation}
\boldsymbol{m}=\sin\Theta(r)\cos\phi(z)\hat{r}+\sin\Theta(r)\sin\phi(z)\,\hat{\psi}+\cos\Theta(r)\,\hat{z}, \label{eq:m-ansatz}
\end{equation}
where $\hat{r}$, $\hat{\psi}$, and $\hat{z}$ are the radial, azimuthal, and axial unit vectors; a cross section of the model is shown in \figref{fig:model}. Since $\cos\phi(z)=\sin[\varphi\sin(\pi z/2c)]$ is odd in $z$, the radial component of the ansatz of Eq.~\eqref{eq:m-ansatz} reverses sign across the midplane, so that the two surfaces carry N\'eel caps of opposite radial sense, while $m_z$ remains symmetric about the midplane. At the wall, $\sin\Theta(L)=-1$. The physical wall helicity is
therefore $\chi(z)=\arg[m_r(L,z)+i m_\psi(L,z)] =\phi(z)+\pi$ modulo $2\pi$. The midplane circulation satisfies $m_\psi(L,0)=-\sigma$. On a continuous angular branch the helicity difference from the bottom face to the top face is $\chi(c)-\chi(-c)=-2\sigma\varphi$. At full twist the top wall points radially inward and the bottom wall radially outward.

To evaluate the dipolar interaction in detail, we decompose the magnetic charge density into volume and surface parts~\cite{Lemesh2018, Schlomann1973}. For the ansatz in Eq.~\eqref{eq:m-ansatz}, the physical volume charge
density and surface charge density are
\begin{equation}
\begin{aligned}
\rho_m &=-\nabla\cdot\boldsymbol M = -M_s\cos\phi(z)\,f(r), \\
f(r)&=\frac{\sin\Theta(r)}{r} +\Theta'(r)\cos\Theta(r),
\end{aligned}
\label{eq:rho-m}
\end{equation}
and
\begin{equation}
\sigma_{m,+}=M_s\cos\Theta(r), \qquad \sigma_{m,-}=-M_s\cos\Theta(r).
\label{eq:sigma-surf}
\end{equation}
When using a normalized charge, we denote it separately by $\rho=\rho_m/M_s$ and $\tilde\sigma_\pm=\sigma_{m,\pm}/M_s$. The demagnetization energy is then obtained as the sum of the surface--surface ($E_{\mathrm{ss}}$), surface--volume ($E_{\mathrm{sv}}$), and volume--volume ($E_{\mathrm{vv}}$) charge interaction energies; this charge-based method has been established in earlier bubble theory~\cite{Schlomann1973}. Together with the closed-form exchange, anisotropy, and Zeeman energies, this defines the tube energy functional $E_{\mathrm{tot}}(\varphi,p)$; we collect all expressions in Appendix~\ref{app:energy}.

The energy functional depends on two parameters, $\varphi$ and $p$. We determine the optimal configuration of the 3D skyrmion by numerically minimizing $E_{\mathrm{tot}}(\varphi,p)$ under joint control of the magnetic field and thickness. To calculate the total energy, we perform the radial and axial integrations on a Gauss--Legendre grid~\cite{Press2007}. We use $K(k)$ for the complete elliptic integral with modulus $k$. The numerical routine takes the parameter $m=k^2$. We regularize this by imposing a cutoff of about $10^{-14}$ on $k$, pushing the singularity to a computable position near $k^2=1$, and by using the logarithmic asymptotic expansion of $K(k^2)$ for $k^2$ close to 1. The minimization over $\varphi$ and $p$ is performed by alternating bounded Brent optimizations~\cite{Brent1973}: for fixed $\varphi$ we minimize over $p\in[0.1,2.0]$, and for fixed $p$ over $\varphi\in[0,\pi/2]$, iterating until $|\Delta p|<10^{-3}$ and $|\Delta\varphi|<10^{-4}$.

\subsection{Asymptotic thickness dependence of the helicity twist}\label{sec:asymptotics}

Only the exchange, surface--volume, and volume--volume contributions depend explicitly on the twist amplitude $\varphi$, which are shown in Appendix~\ref{app:energy}. The anisotropy and Zeeman terms depend on the twist only indirectly through the optimized radial parameter $p$. For the asymptotic analysis below, $p$ is first held fixed. We then include the dependence $p=p(c)$ generated by the full minimization numerically. We now define
$D_m\equiv\mu_0M_s^2, I(p)=\int_0^R\sin^2\Theta(r)\,r\,dr. $ The exchange contribution to the energy density $\varepsilon=E/(2\pi R^2c)$ is
\begin{equation}
\varepsilon_{\mathrm{ex}}^{(\varphi)} = \frac{A\pi^2I(p)}{4R^2c^2}\varphi^2.
\label{eq:eps-ex}
\end{equation}
This expression is exact for the chosen axial profile because $\phi'(z)$ is linear in $\varphi$.

Since $\cos\phi(z) = \sin\left[\varphi\sin\left(\frac{\pi z}{2c}\right)\right], $ the small-twist expansion is
\begin{equation}
\cos\phi(z) = \varphi\sin\left(\frac{\pi z}{2c}\right) +O(\varphi^3). \label{eq:cosphi-small}
\end{equation}
The radial coefficients entering the magnetostatic terms must carry the appropriate SI prefactor. We define
\begin{equation}
\alpha(p) = -\frac{16}{\pi} D_m\int_0^R r\,\Theta'(r)\sin^2\Theta(r)\,dr, \label{eq:alpha}
\end{equation}
and
\begin{equation}
\beta(p) = \frac{32}{\pi^2}D_m \int_0^R r\,f(r)^2\,dr. \label{eq:beta}
\end{equation}
With these definitions, the leading thin-disk energy terms for the surface--volume and volume--volume contributions, respectively, are
\begin{equation}
\varepsilon_{\mathrm{sv}} = \frac{\alpha(p)c}{2\pi R^2} \int_0^{\pi/2} t\sin(\varphi\sin t)\,dt, \label{eq:eps-sv}
\end{equation}
and
\begin{equation}
\varepsilon_{\mathrm{vv}} = \frac{\beta(p)c^2}{2\pi R^2} \int_0^{\pi/2} \sin(\varphi\sin t) \left[
\int_0^t t'\sin(\varphi\sin t')\,dt' \right]dt. \label{eq:eps-vv}
\end{equation}

Because the full magnetostatic kernels contain the finite-radius geometry, there is no universal algebraic expression in terms of only $A$, $I(p)$, and $\beta(p)$. For $\varphi\ll1$, we obtain
$\int_0^{\pi/2} t\sin(\varphi\sin t)\,dt = \varphi+O(\varphi^3)$. Consequently, in the thin-disk limit, it can be written as
\begin{equation}
\varepsilon^{(\varphi)} \simeq \frac{A\pi^2I(p)}{4R^2c^2}\varphi^2 + \frac{\alpha(p)c}{2\pi R^2}\varphi.
\label{eq:thin-energy}
\end{equation}
We compare the two thickness limits using the total energy difference at fixed disk radius $R$ and radial exponent $p$,
\begin{equation}
\Delta E(\varphi;c,p) =E(\varphi,p;c)-E(0,p;c),\qquad c=t_N/2 .
\label{eq:twist-energy-difference}
\end{equation}
The axial profile retains the shape $s(z)=\sin(\pi z/2c)$ as the thickness is varied.

Multiplying the energy density by the disk volume $2\pi R^2c$ gives the leading twist-dependent terms
\begin{equation}
\Delta E \simeq \frac{A\pi^3 I(p)}{2c}\,\varphi^2 +\alpha(p)c^2\varphi.
\label{eq:thin-twist-total}
\end{equation}
The first term is the exchange cost of rotating the helicity through the thickness. The second term follows from
$\int_0^{\pi/2}t\sin(\varphi\sin t)\,dt =\varphi+O(\varphi^3)$. For the chosen radial profile, $\Theta'(r)>0$ and hence
$\alpha(p)<0$ by Eq.~\eqref{eq:alpha}. Minimizing Eq.~\eqref{eq:thin-twist-total} gives
\begin{equation}
\varphi^*(c,p) \sim \frac{|\alpha(p)|}{A\pi^3I(p)}\,c^3 = \frac{|\alpha(p)|}{8A\pi^3I(p)}\,t_N^3 , \qquad t_N\to0 .
\label{eq:phi-thin}
\end{equation}

Write the small-twist expansion of the full energy as
\begin{equation}
\Delta E=-S(c,p)\varphi+K(c,p)\varphi^2+O(\varphi^3), \label{eq:general-small-twist-energy}
\end{equation}
where $S=-\partial_\varphi E|_{\varphi=0}$ and $K=\tfrac12\partial_\varphi^2E|_{\varphi=0}$. For the prescribed axial profile, the surface--volume coefficient approaches $S_\infty(p)$, whereas the quadratic coefficient satisfies $K(c,p)/c\to K_\infty(p)>0$. The former limit reflects the finite coupling to the two faces. The latter follows because the trial profile distributes volume charge over a depth proportional to $c$.

For $S_\infty(p)>0$, minimization of the leading energy $-S_\infty(p)\varphi+K_\infty(p)c\varphi^2$ gives
\begin{equation}
\varphi^*(c,p) \sim \frac{S_\infty(p)}{2K_\infty(p)c} = \frac{S_\infty(p)}{K_\infty(p)}\,t_N^{-1}, \qquad t_N\to\infty .
\label{eq:phi-thick}
\end{equation}
For $S_\infty(p)<0$, the constrained small-twist minimum lies at $\varphi=0$. If $S_\infty(p)=0$, the leading balance above does not determine the exponent. Appendix~\ref{app:energy} derives the limiting coefficients.

Equations~\eqref{eq:phi-thin} and \eqref{eq:phi-thick} describe opposite limits of the same variational family at fixed $p$. At intermediate thicknesses we minimize the full energy over both $\varphi$ and $p$. A tube whose surface twist localizes within a thickness-independent penetration depth requires a different axial profile.

\subsection{Hopf index of the axisymmetric variational texture}\label{sec:hopf}

Skyrmions are non-trivial topological structures in two dimensions; therefore, in 3D magnetic systems, we define the skyrmion topological charge for each layer. For a layer at fixed $z$, the 2D skyrmion topological charge is
\begin{equation}
Q(z) = \frac{1}{4\pi} \int \boldsymbol m\cdot \left( \partial_x\boldsymbol m\times \partial_y\boldsymbol m \right)\,dx\,dy. \label{eq:Qz}
\end{equation}
Because the present disk is finite and its boundary magnetization is not uniform, $Q(z)$ is generally not quantized. It should therefore be regarded as a layer-resolved diagnostic rather than a strict topological invariant. We therefore use the layer-resolved values to characterize the 3D texture. The average topological charge of an $N_{\text{tot}}$-layer system is $Q_{\mathrm{av}}=\sum_z Q(z)/N_{\text{tot}}$.

For 3D characterization, we compute the Hopf index $Q_{\mathrm{H}}$ of the full magnetization field using the numerical procedure in Ref.~\cite{Knapman2025} (see Appendix~\ref{app:hopf}). Within the model for the magnetization in Eq.~\eqref{eq:m-ansatz}, $\Theta(r)\in[\pi,2\pi]$. In standard spherical coordinates the physical field $\boldsymbol m$ therefore has polar angle $\theta_{\rm phys}=2\pi-\Theta$ and azimuth $\Phi_{\rm phys}=\psi+\phi+\pi$ modulo $2\pi$. The antipodal reference field $-\boldsymbol m$ has standard angles $\bar\theta=\Theta-\pi$ and $\bar\Phi=\psi+\phi$. Under a consistent choice of vector potential, reversal changes both the emergent field and its vector potential by a sign change, preserving their scalar product.

For the radial integral we use the antipodal reference field and define
\begin{align}
\bar\theta(r)&=\Theta(r)-\pi=\pi\left(\frac{r}{R}\right)^p,\label{eq:theta-bar}\\\bar\theta'(r)&\equiv\frac{d\bar\theta(r)}{dr}
=\frac{\pi p}{R}\left(\frac{r}{R}\right)^{p-1},\qquad 0<r\leq R.\label{eq:theta-bar-prime}
\end{align}
Here $\bar\theta'$ denotes a radial derivative at fixed $R$ and $p$. The axial derivative is
\begin{equation}
\phi'(z)\equiv\frac{d\phi(z)}{dz}=-\frac{\sigma\pi\varphi}{2c}\cos\left(\frac{\pi z}{2c}\right).\label{eq:phi-z-prime}
\end{equation}
For unit azimuthal winding, the reduced index in the adopted orientation convention~\cite{Parker2024} factorizes as
\begin{equation}
Q_{\rm H}=\frac{1}{4\pi}\left[\int_0^R\sin\bar\theta(r)\,\bar\theta'(r)\,dr\right]\left[\int_{-c}^{c}\phi'(z)\,dz\right].
\label{eq:QH-factorized}
\end{equation}
The radial factor depends only on the endpoint angles,
\begin{equation}
\int_0^R\sin\bar\theta\,\bar\theta'\,dr=[-\cos\bar\theta]_0^R=2,
\end{equation}
whereas the axial factor is the unwrapped helicity difference
$\phi(c)-\phi(-c)=-2\sigma\varphi$. Hence
\begin{equation}
Q_{\rm H}=\frac{\phi(c)-\phi(-c)}{2\pi}=-\frac{\sigma\varphi}{\pi}.\label{eq:QH-final}
\end{equation}
The open end faces carry emergent flux, so the boundary and vector-potential prescription is part of its definition. Within the imposed interval $0\leq\varphi\leq\pi/2$, this reduced axisymmetric expression satisfies $|Q_{\mathrm H}|\leq\frac12$. The value $|Q_{\mathrm H}|=1/2$ corresponds to the fully twisted limit of the trial function, in which the two surfaces have opposite Néel helicities. The sign of $Q_{\mathrm{H}}$ originates from the chirality parameter $\sigma$: different chiralities of the central Bloch skyrmion produce opposite winding directions (clockwise or counterclockwise) of the magnetization along the $z$ direction during the twisting toward the two ends, as illustrated in \figref{fig:left-right}. In the energy expressions of Appendix~\ref{app:energy}, the chirality enters only through $\cos\phi(z)=\sin[\varphi\sin(\pi z/2c)]$ and through $\phi'(z)^2$, neither of which depends on $\sigma$, so the chirality changes the winding direction but not the twisting amplitude. The physically meaningful quantity is therefore the absolute value of the twisting angle, and we discuss $|Q_{\mathrm{H}}|$ throughout.

For a finite magnetic nanodisk, the numerical Hopf index extracted from a 3D micromagnetic configuration depends on the discretization, the gauge choice for the emergent vector potential, and how the open
boundaries are closed outside the sample~\cite{Parker2024,Knapman2025}. We evaluate $Q_{\mathrm{H}}$ in Coulomb gauge via fast Fourier transforms (FFTs) from the emergent magnetic field $\boldsymbol{B}_e$ and monitor the
emergent monopole density $\rho_e=\nabla\cdot\boldsymbol{B}_e$ as a direct quality check, as detailed in Appendix~\ref{app:hopf}. When the same finite cylindrical mask, background embedding, and FFT Coulomb-gauge pipeline are applied to analytic fields generated from Eq.~\eqref{eq:m-ansatz} at $\varphi=0$, $\pi/4$, and $\pi/2$ ($\sigma=\pm1$), the numerical estimates approach the reduced axisymmetric values $Q_{\mathrm{H}}=0$, $-\sigma/4$, and $-\sigma/2$, respectively.

\begin{figure*}[htbp]
\centering
\includegraphics[width=\textwidth]{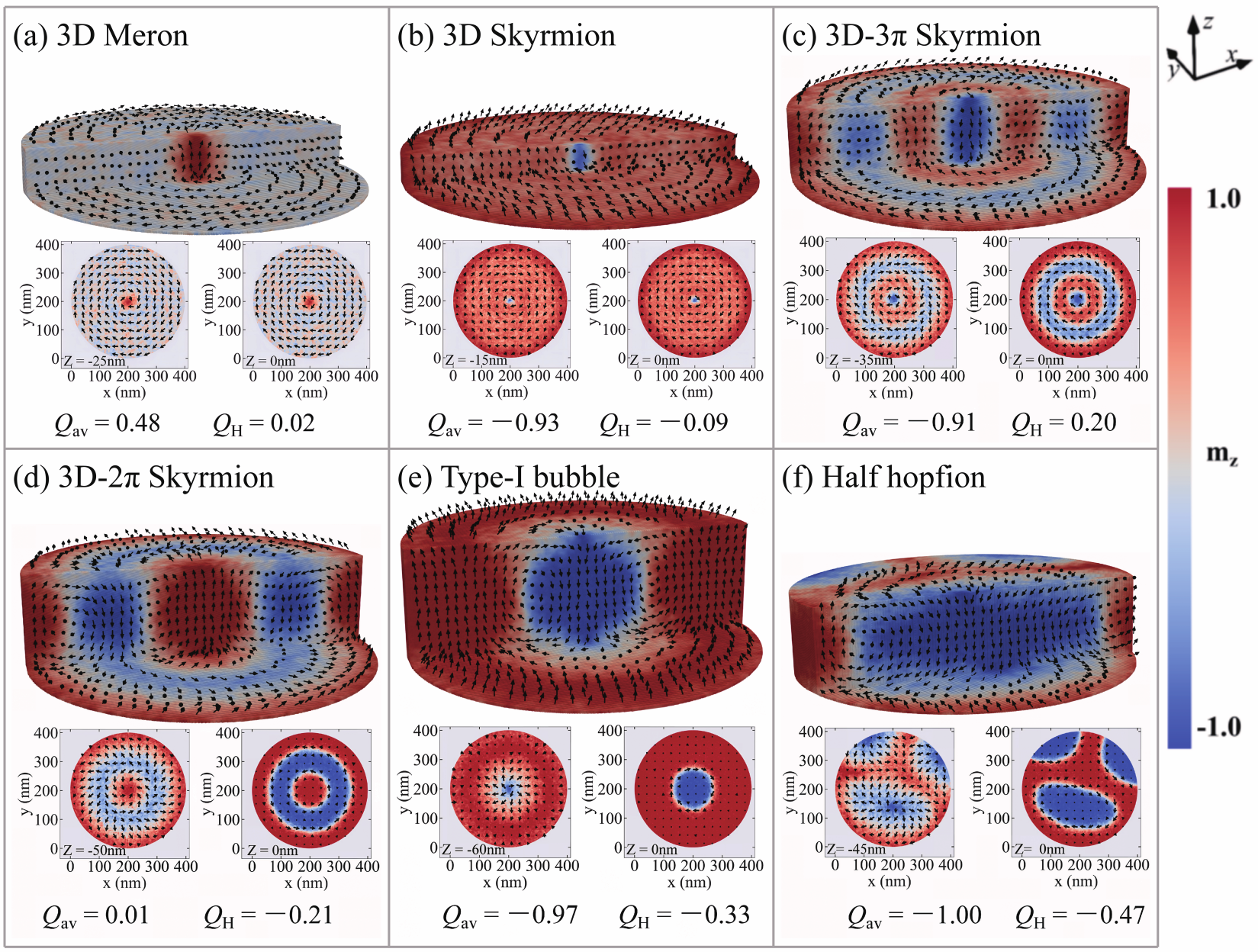}
\caption{Representative 3D magnetic configurations with cross-sectional profiles and $x$--$y$ slices: (a) meron tube, (b) 3D skyrmion tube, (c) $3\pi$ skyrmion tube, (d) $2\pi$ skyrmion (skyrmionium) tube, (e) Type-I bubble, and (f) half-hopfion. In each panel, the upper subplot shows the tube's cross-sectional profile, and the two lower subplots show the bottom-plane and mid-plane slices. Below each panel, we indicate the Hopf index $Q_{\text H}$ and the layer-averaged skyrmion number $Q_{\text av}$ (the average skyrmion number over all layers). The color encodes the normalized magnetization component $m_z$ (red: $m_z=1$; blue: $m_z=-1$). At 30 and 50~nm, the mid-plane and bottom-plane textures are predominantly Bloch-type. With increasing thickness, the helicity twists gradually from the central Bloch configuration toward N\'eel-type caps at the two surfaces; this N\'eelization provides partial flux closure, so the regions with $|m_z|\approx1$ in the $x$--$y$ plane shrink continuously along the $z$ direction (visible as a lighter color on the bottom plane relative to the mid-plane). The N\'eelization induces a spatial winding of the magnetization and a nontrivial Hopf index. Panels are ordered with increasing $|Q_{\mathrm{H}}|$.}
\label{fig:structure_2x3}
\end{figure*}

\section{Results and Discussion}
\label{sec:results}

We performed extensive thickness--magnetic-field scans on Fe$_3$Sn$_2$ nanodisks with a radius of 200~nm, covering thicknesses of 30--300~nm and fields of 0--300~mT, and identified six typical complex 3D magnetic topological configurations, shown in \figref{fig:structure_2x3}. Panels (a)--(f) display 3D meron tubes, skyrmion tubes, $3\pi$ skyrmion tubes, $2\pi$ skyrmion tubes (skyrmionium tubes), Type-I magnetic bubbles~\cite{Kong2023}, and half-hopfions, respectively. To clearly display the different configurations, each structure is shown in three subplots: the upper one shows the cross-sectional profile of the tube, and the lower two show the $x$--$y$ cross sections of the bottom and middle layers. Arrows represent the in-plane magnetization unit vectors, and the color scheme encodes $m_z$ ($m_z=1$ red, $m_z=-1$ blue, $m_z=0$ white).

\begin{figure}[htbp]
\centering
\includegraphics[width=1.0\columnwidth]{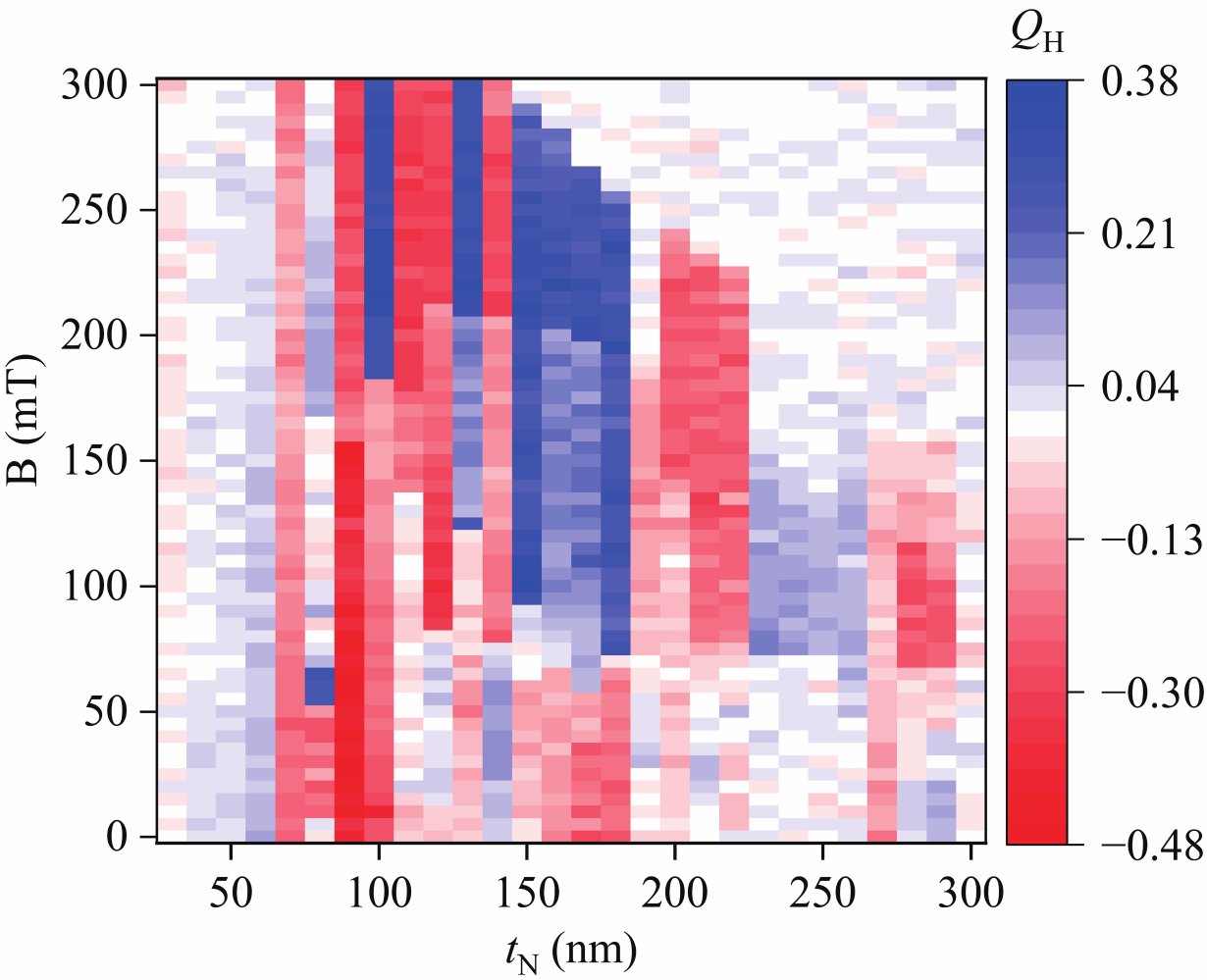}
\caption{Simulated Hopf-index map in the magnetic-field--thickness ($B$, $t_N$) plane. For thicknesses below 50~nm, $|Q_{\mathrm{H}}|$ of all textures is below 0.1. As the thickness increases, the textures become progressively more complex, indicating that the magnetization not only rotates in-plane but also winds along the third dimension. The asymmetric color-bar range ($-0.48$ to $0.38$) is set by the extreme values attained on the sampled $(B,t_N)$ grid; the negative and positive extremes correspond to textures of opposite chirality $\sigma$, and $|Q_{\text H}|$ itself reaches its grid maximum near $t_N=90$~nm.}
\label{fig:QH}
\end{figure}

From Figs.~\ref{fig:structure_2x3}(a) and (b), the structures formed at small thicknesses (30--50~nm) have both the middle and the bottom layers dominated by in-plane magnetization, and the overall texture is Bloch-type. In thin disks, the magnetization preferentially adopts an in-plane orientation to lower the system energy~\cite{Wu2022}. As the thickness increases, the magnetization gradually N\'eelizes from the central Bloch-type configuration at $z=0$ toward the bottom surface at $z=-c$, and this transformation twists in opposite directions toward the two surfaces. In addition, the regions with $|m_z|\approx1$ in the $x$--$y$ plane shrink continuously along $z$, appearing in \figref{fig:structure_2x3} as markedly lighter colors in the bottom-layer cross section than in the middle-layer cross section. The degree of twisting along the $z$ direction therefore changes significantly with thickness across these 3D topological structures. To capture this thickness-modulated twisting, we characterize the structures by the Hopf index $Q_{\mathrm{H}}$, computed from the simulations with the five-point discretization of Ref.~\cite{Knapman2025}. \figref{fig:QH} presents the resulting map of the Hopf index in the field--thickness plane.

\figref{fig:QH} reveals a clear nonmonotonic thickness dependence. Below about 50~nm, the Hopf indices of the 3D skyrmions and 3D merons are close to zero, corresponding to nearly untwisted Bloch-type structures; in the 70--180~nm range, $|Q_{\mathrm{H}}|$ increases substantially, signaling a clearly nontrivial 3D topology, and reaches its maximum at 90~nm; at still larger thicknesses, $|Q_{\mathrm{H}}|$ decreases again. The sign of $Q_{\mathrm{H}}$ originates from the chirality $\sigma$ of the central Bloch skyrmion, representing two opposite winding directions (see \figref{fig:left-right}), and its absolute value is proportional to the Bloch-to-N\'eel twisting amplitude at the surfaces~\cite{Parker2024}, in agreement with Eq.~\eqref{eq:QH-final}. At $t_N=90$ nm, the relaxation yields an elliptical Type-I-like bubble at zero applied field. A separate configuration at $t_N=80$ nm and $B_{\text z}=100$ mT exhibits the depth-dependent structure shown in Figs. S1 and S2 of the Supplementary Materials \cite{supply}. This 3D magnetic topological bubble has been observed in Fe$_3$Sn$_2$ nanodisks by applying a tilted magnetic field \cite{Kong2023}. Both surfaces of this structure exhibit skyrmion states that gradually transition to a topologically trivial state toward the center of the material. Figure S2 in the Supplementary Materials illustrates how the topological charge of a single-layer skyrmion varies with thickness \cite{supply}. Unlike the scenario with an applied skew magnetic field, the skyrmion in this case does not take on a standard circular shape; instead, it appears distorted.

\begin{figure}[htbp]
\centering
\includegraphics[width=1.0\columnwidth]{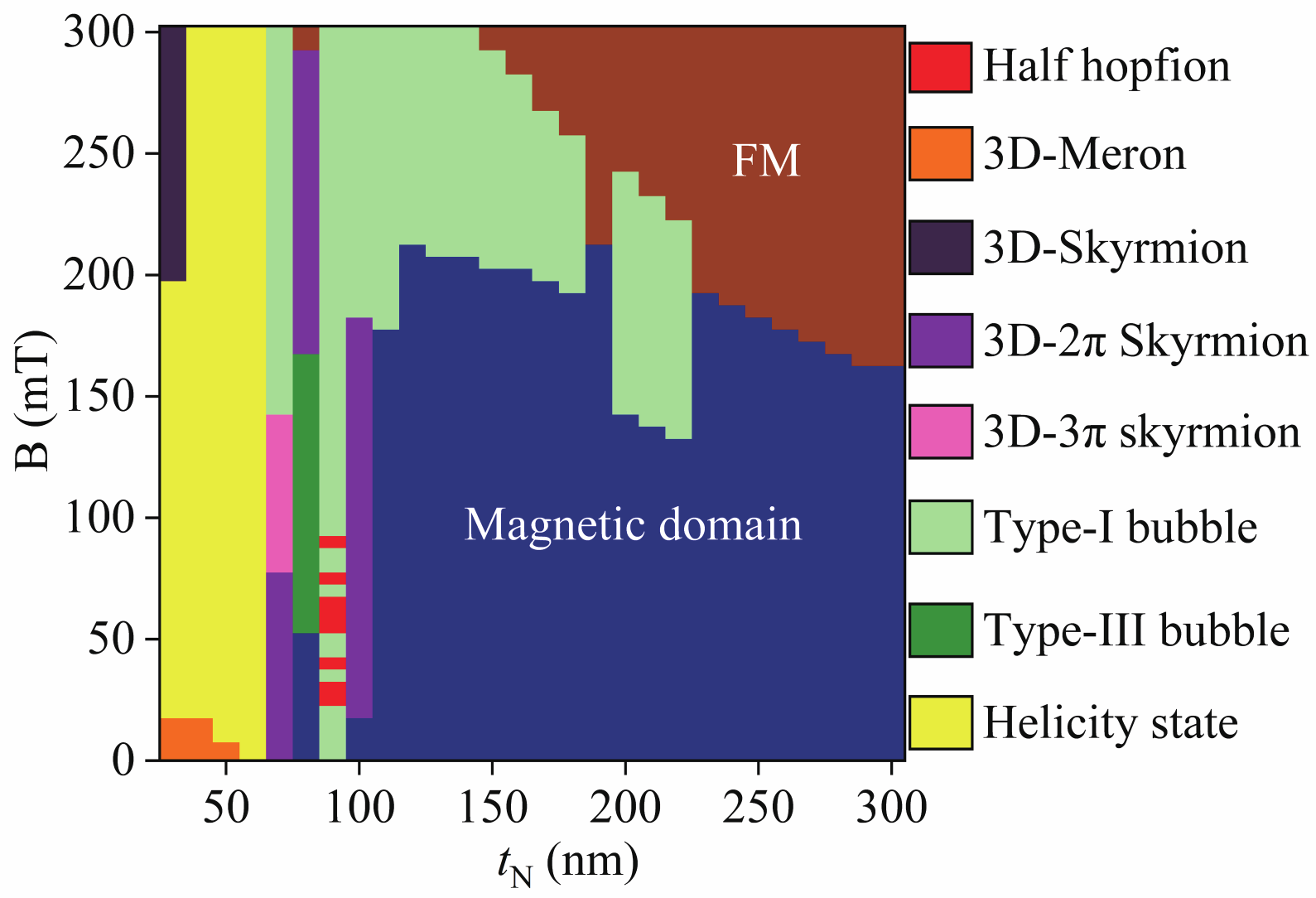}
\caption{Map of relaxed magnetic textures as a function of disk thickness $t_N$ and perpendicular induction $B_{\mathrm{z}}$. Colored regions denote the relaxed state at each $(B_{\mathrm{z}},t_N)$: ferromagnetic (FM), stripe/magnetic-domain state, helicity state in thin disks, and the 3D topological textures of \figref{fig:structure_2x3} (3D-Meron, 3D-Skyrmion, 3D-$2\pi$ and 3D-$3\pi$ skyrmion tubes, Type-I and Type-III bubbles, and half-hopfions). Type-dependence on thickness N\'eel-twisted caps at both faces and a Bloch-type core at the midplane; Type-III bubbles carry topologically nontrivial twisted skyrmion states near the faces and a topologically trivial core at the midplane (slice views in the Supplemental Material~\cite{supply}).}

\label{fig:phase-picture1}
\end{figure}

The map in \figref{fig:phase-picture1} shows relaxed 3D magnetic textures as a function of disk thickness and perpendicular field. Below approximately 100 nm, the relaxed textures consist of meron-like configurations and nested structures with multiple radial magnetization reversals. We use the labels $2\pi$-like and $3\pi$-like to describe their radial profiles. We determine the net skyrmion charge of each layer independently from Eq.~\eqref{eq:Qz}. In thicker disks it is a stripe domain~\cite{Wu2022}. For thicknesses below about 100~nm, the phase diagram contains nested radial textures, including meron-like states and $2\pi$- and $3\pi$-like skyrmion tubes. We classify them based on the number of radial reversals and the layer-resolved magnetization profiles. The average layer skyrmion number is obtained directly from $Q_{\mathrm{av}}=N_{\text{tot}}^{-1}\sum_zQ(z)$ and is reported together with the corresponding layer-resolved $Q(z)$ data. The three-fold classification by $|Q_{\text H}|$ above applies to an \emph{isolated} skyrmion tube; for meron and nested $2\pi$/$3\pi$ tubes the reported $Q_{\text H}$ serves only as a layer-resolved diagnostic, and the opposite signs in Figs.~1(c) and 1(d) reflect different chirality $\sigma$ of the central Bloch core (cf. \eqref{eq:QH-final}), not a violation of the $|Q_{\text H}|$ ordering stated in the Fig.~\figref{fig:structure_2x3}.

Based on the Hopf index, we determine the net skyrmion charge of each layer according to $|Q_{\mathrm{H}}|$. For $|Q_{\mathrm{H}}|\in[0,0.1]$, the Bloch-to-N\'eel twisting is almost negligible, and all layers are close to Bloch-type skyrmions (weakly twisted 3D skyrmion tubes); we call these \emph{3D skyrmions}. For $|Q_{\mathrm{H}}|\in[0.1,0.45]$, the structure develops a significant N\'eelization along the depth direction, corresponding to strongly twisted Type-I-like bubbles. For $|Q_{\mathrm{H}}|\in[0.45,0.5]$, the twisting approaches complete N\'eelization and the structure is a near half-hopfion. 3D skyrmions have been observed in previous experiments~\cite{Wu2022}, but detailed investigations of their 3D structure have been limited by experimental constraints. We use the term ``half-hopfion'' operationally for a relaxed texture whose numerically evaluated Hopf index is close to the half-integer value predicted by the fully twisted axisymmetric reference model and whose two surfaces carry opposite Néel-like helicities. Because the simulated nanodisk is a finite open system and may contain parasitic domains or elliptic distortions, the numerical value need not be exactly $1/2$. The designation therefore refers to the texture's topology and helicity structure, not to an exact quantization protected by periodic or fixed boundary conditions.

\begin{figure}[htbp]
\centering
\includegraphics[width=1.0\columnwidth]{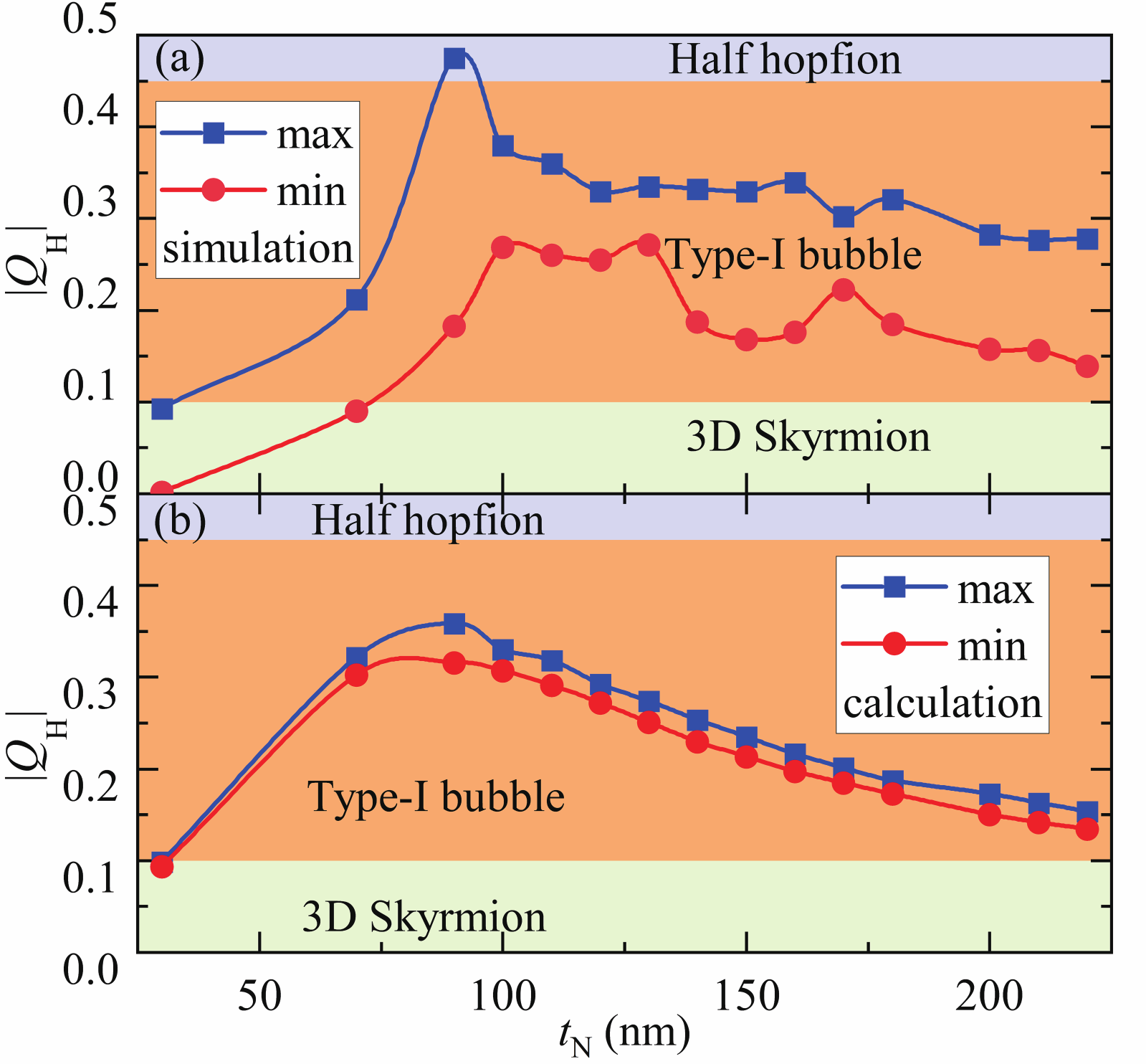}
\caption{Comparison of the field-tunable range (maximum and minimum curves)
of $\vert{}Q_{\mathrm{H}}\vert{}$ from micromagnetic simulations (a) and from the
variational theoretical model (b). The model reproduces the nonmonotonic
thickness trend of the reduced axisymmetric twist. Deviations near $90$~nm
are enhanced by parasitic edge domains, elliptic deformation, and the
layer-dependent wall radius and nonuniform helicity of the relaxed textures.
The shaded intervals indicate operational regimes rather than thermodynamic
phase boundaries: light green, 3D skyrmions ($\vert{}Q_{\mathrm{H}}\vert{}\in[0,0.1]$);
orange, Type-I bubbles ($\vert{}Q_{\mathrm{H}}\vert{}\in[0.1,0.45]$); light purple,
half-hopfions ($\vert{}Q_{\mathrm{H}}\vert{}\in[0.45,0.5]$).}\label{fig:QH-range}
\end{figure}

\begin{figure}[htbp]
\centering
\includegraphics[width=1.0\columnwidth]{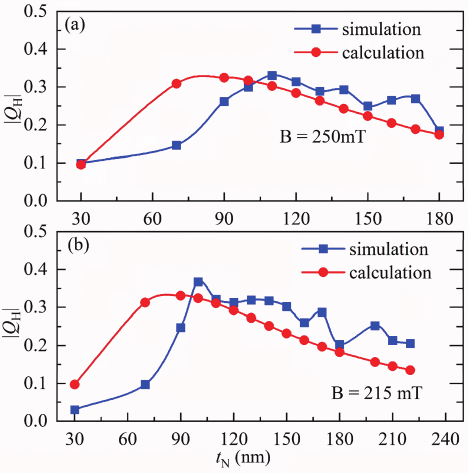}
\caption{Thickness-dependence of the Hopf index $Q_{\mathrm{H}}$ at fixed applied induction (a) $B_{\text z}=250$~mT and (b) $B_{\text z}=215$~mT. The figure compares micromagnetic results (red) with the two-parameter variational model (black).}\label{fig:QH-tN}
\end{figure}

For N\'eelization twisting from the midplane toward the surfaces of a single 3D skyrmion in a confined nanodisk, we compare model calculations with micromagnetic simulations. \figref{fig:QH-range} compares the Hopf indices of the skyrmion tubes under field control at each thickness: the upper and lower curves give the maximum and minimum $|Q_{\mathrm{H}}|$ values reached by field tuning at that thickness, with panel (a) showing the simulations and panel (b) the model. The thickness trend of $|Q_{\mathrm{H}}|$ from the model agrees with the simulations, first increasing and then decreasing with thickness, and the model extrema fall within the simulation range. The deviations are largest around 90~nm, for two reasons. First, the half-hopfion obtained at 90~nm is reached at low magnetic fields, where the structure is usually accompanied by edge domains that squeeze and deform the skyrmion, making its projection onto the $x$--$y$ plane an ellipse (see \figref{fig:structure_2x3}(f)); this deformation may further promote the mutual entanglement of magnetization fibers and enlarge the Hopf index in this region. Second, the model contains only the axial degree of freedom of the in-plane angle: it assumes the same twisting amplitude at every radial position at a given height $z$ and a rigid radial profile $m_z(r)$ in all layers; these approximations inevitably introduce deviations from the micromagnetic simulations. Nevertheless, the agreement demonstrates that the model and its minimization algorithm reliably predict the twisting of single 3D skyrmion tubes in nanodisks.

\begin{figure}[htp]
\centering
\includegraphics[width=1.0\columnwidth]{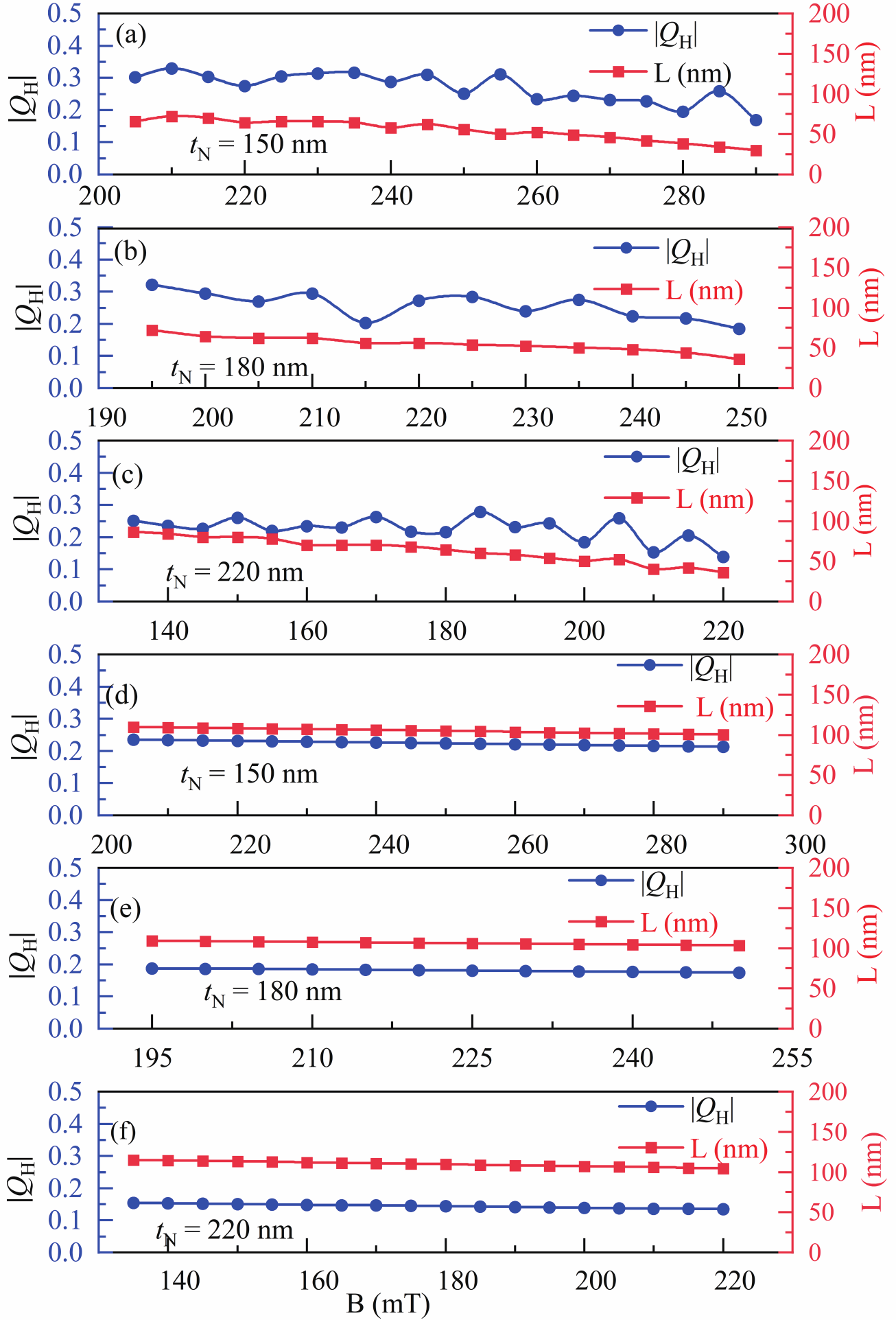}
\caption{Magnetic-field dependence of the Hopf index and domain-wall radius. Panels (a)--(c) show micromagnetic results and panels (d)--(f) show variational-model results. In the model, the field changes the domain-wall radius through $p$ and modifies the twist only indirectly. In the micromagnetic texture, the radius and helicity generally depend on $z$, whereas the variational model uses a common radial profile for all layers. The comparison therefore tests the dominant trend rather than an exact layer-by-layer correspondence.}\label{fig:QH-B-L}
\end{figure}

\figref{fig:QH-tN} shows the thickness modulation of the N\'eelization twisting more clearly for two fixed fields, e.g., 250 and 215~mT. We chose these fields because larger fields (generally above 200~mT) are needed to stabilize skyrmions at small thicknesses, while smaller fields (about 150--250~mT) suffice at larger thicknesses; together, they cover skyrmion states across the full thickness range. At fixed field, $|Q_{\mathrm{H}}|$ again first increases and then decreases with thickness. Specifically, a skyrmion tube stabilized by dipolar interactions (rather than DMI) is Bloch-type through all layers when the disk is thin; as the thickness grows, the tube evolves into a Type-I magnetic bubble whose chirality varies along the depth; at still larger thickness, the structure returns toward the 3D skyrmion. At both fields, the simulated index decreases on the thick side of the maximum. The fixed-profile model reproduces this trend. The thickness interval sampled here does not establish an asymptotic exponent or determine the penetration depth of the surface twist. We note that the model peak in $|Q_{\text H}|$ is shifted to slightly larger thickness than in the simulation; this offset, like the larger deviation near 90~nm seen in Fig.~\figref{fig:QH-range}, stems from the rigid radial profile and the absence of edge domains in the two-parameter ansatz, and should be read as agreement on the trend rather than on the peak position.

Finally, \figref{fig:QH-B-L} shows the magnetic-field control of the N\'eelization twisting, where $L$ denotes the domain-wall radius of the skyrmion tube (the position where $m_z=0$). The left panels, Figs.~\ref{fig:QH-B-L}(a)--(c), are micromagnetic simulation results, and the right panels, Figs.~\ref{fig:QH-B-L}(d)--(f), are model results. Within the variational model, the applied field enters explicitly through the Zeeman term, which depends on the radial exponent $p$ but not directly on $\varphi$. Hence, the field changes the twist indirectly through the optimized radial profile: $B_{\text z} \rightarrow p^*(B_{\text z},c) \rightarrow \alpha[p^*(B_{\text z},c)]$, $ \beta[p^*(B_{\text z},c)]\rightarrow\varphi^*(B_{\text z},c)$. This is a mechanism internal to the present two-parameter ansatz. In the full micromagnetic solutions, the domain-wall radius can vary with $z$, $L=L(z)$, whereas the present model assumes a single radius for all layers. The comparison with simulations should therefore be interpreted as a comparison of the dominant trend rather than an exact layer-by-layer mapping. At fixed thickness, increasing $B_{\text z}$ reduces the radius of the reversed core. In the variational model, the Zeeman energy depends on $p$, and the resulting change in the radial profile shifts the minimum of the twist-dependent energy. The simulated tube also changes shape along its depth, whereas the model assigns a common wall radius to all layers. This constraint limits the quantitative comparison of wall positions. Over much of the sampled thickness range, the field-tunable width of $|Q_{\mathrm{H}}|$ is approximately 0.10–0.15.

\section{Conclusions}

We have combined micromagnetic simulations with a variational model to investigate 3D magnetic textures in confined Fe$_3$Sn$_2$ nanodisks. The simulations reveal meron-like tubes, skyrmion tubes, nested $2\pi$- and $3\pi$-like textures, Type-I-like magnetic bubbles, and strongly twisted hybrid skyrmion tubes-half-hopfions. The magnitude of the numerically evaluate, not $|Q_{\rm H}|$ depends nonmonotonically on thickness, with the largest values occurring near $t_N\simeq90$~nm for the present disk radius and material parameters.

For an isolated tube with a fixed radial profile, the variational model gives $\varphi^*\propto t_N^3$ in the thin-disk limit. For the prescribed axial profile and a positive limiting surface--volume driving coefficient, it gives $\varphi^*\propto t_N^{-1}$ in the thick-disk limit. The cubic
growth reflects the exchange cost of twisting over a short distance. The inverse-thickness decay arises when a finite surface driving term competes with a volume-charge cost that grows with the twisted tube length. At the variational minimum, $|Q_{\rm H}|=\varphi^*/\pi$, so the hopfion index inherits both limiting powers on the corresponding branch. The perpendicular field changes the optimized radial profile through the Zeeman energy, thereby shifting the twist minimum. The finite-thickness results establish a nonmonotonic trend; the limiting exponents are predictions of the fixed-profile model.

The present model describes helicity twisting of an isolated skyrmion tube. The classification of relaxed textures in the phase diagram is operational and does not by itself establish thermodynamic phase boundaries. A complete theory of field- and thickness-driven transitions must compare all competing branches, including meron, stripe, ferromagnetic, skyrmionium, and nested skyrmion states. Subject to these limitations, the combined numerical and variational results provide a physically transparent framework for analyzing thickness- and field-dependent helicity twisting in dipolar 3D magnetic textures.

\begin{acknowledgments}
This work is supported by the Jiangsu Key Laboratory of Low-Dimensional Material Physics and Physical State Manipulation Open Projects Fund (No.~LDMP2602), the Science and Technology Program of Xuzhou (No.~KC25001), and the National Natural Science Foundation of China (Grant Nos.~12374079 and 11604380).
The authors thank the Brazilian agencies CNPq (Conselho Nacional de Desenvolvimento Científico e Tecnológico), CAPES (Coordenação de Aperfeiçoamento de Pessoal de Nível Superior) and FACEPE (Fundação de Amparo à Ciência e Tecnologia do Estado de Pernambuco) for their support. This work was carried out within the National Institute of Science and Technology of Spintronics and Advanced Magnetic Nanostructures (INCT-SpinNanoMag, CNPq grant 406836/2022-1) and the National Institute of Science and Technology of Neural Computation (INCT Computação Neural, CNPq grant 408389/2024-9).
\end{acknowledgments}

\section*{Appendix}
\appendix
\renewcommand{\thefigure}{A\arabic{figure}}
\setcounter{figure}{0}

\section{Micromagnetic simulation details}\label{app:sim}

We perform the simulations using the GPU-accelerated micromagnetic package Mumax$^3$ ~\cite{Vansteenkiste2014}. The energy functional contains exchange, uniaxial anisotropy, demagnetization, and Zeeman contributions as shown in Eq. \eqref{eq:E-tot}.
The micromagnetic parameters are $M_s=622.7$~kA/m, $\alpha=0.1$, exchange stiffness $A=8.25$~pJ/m, and anisotropy constant $K_u=54.5$~kJ/m$^3$~\cite{Kong2023}. The nominal temperature is $300$~K, and a stochastic thermal field is included in the static and dynamical relaxation for energy-variation and LLG-equation simulations. 

The simulation cell is $4\times4\times2.5~\mathrm{nm^3}$. The disk thickness varies from 30 to 300~nm in 10-nm increments, and the applied induction $B_{\text z}$ varies from 0 to 300~mT in 5-mT increments. Based on the model analysis, we conducted more detailed tests on sample thickness and magnetic field strength. The field is applied along the $z$ direction. We compare the standard grid with cells of $3\times3\times2.5~\mathrm{nm^3}$ and $2\times2\times2.5~\mathrm{nm^3}$, different initial states, longer
relaxation times, and independent minimization protocols~\cite{Joos2023}. For reference, the exchange length associated with the parameters above is
\begin{equation}
\ell_{\mathrm{ex}} = \sqrt{\frac{2A}{\mu_0M_s^2}} \simeq5.8~\mathrm{nm}.
\label{eq:exchange-length}
\end{equation}
This value provides a useful scale for evaluating the in-plane and out-of-plane discretization. The mesh-convergence analysis was performed for the quantities of interest rather than inferred only from the mesh
size.

Because the axial twist is central to this work, convergence was also tested with respect to the $z$-direction cell size. The extracted quantities $Q(z)$, $Q_{\mathrm H}$, the surface helicities, and the domain-wall radius $L(z)$ change by less than the stated numerical uncertainty upon axial refinement. For high-symmetry disks, we use a controlled small perturbation only to remove artificial numerical symmetry; we record the perturbation amplitude and its effect on the final energy. 

\section{Model magnetization distribution and energy integrals}
\label{app:energy}

\begin{figure}[htbp]
\centering
\includegraphics[width=0.8\columnwidth]{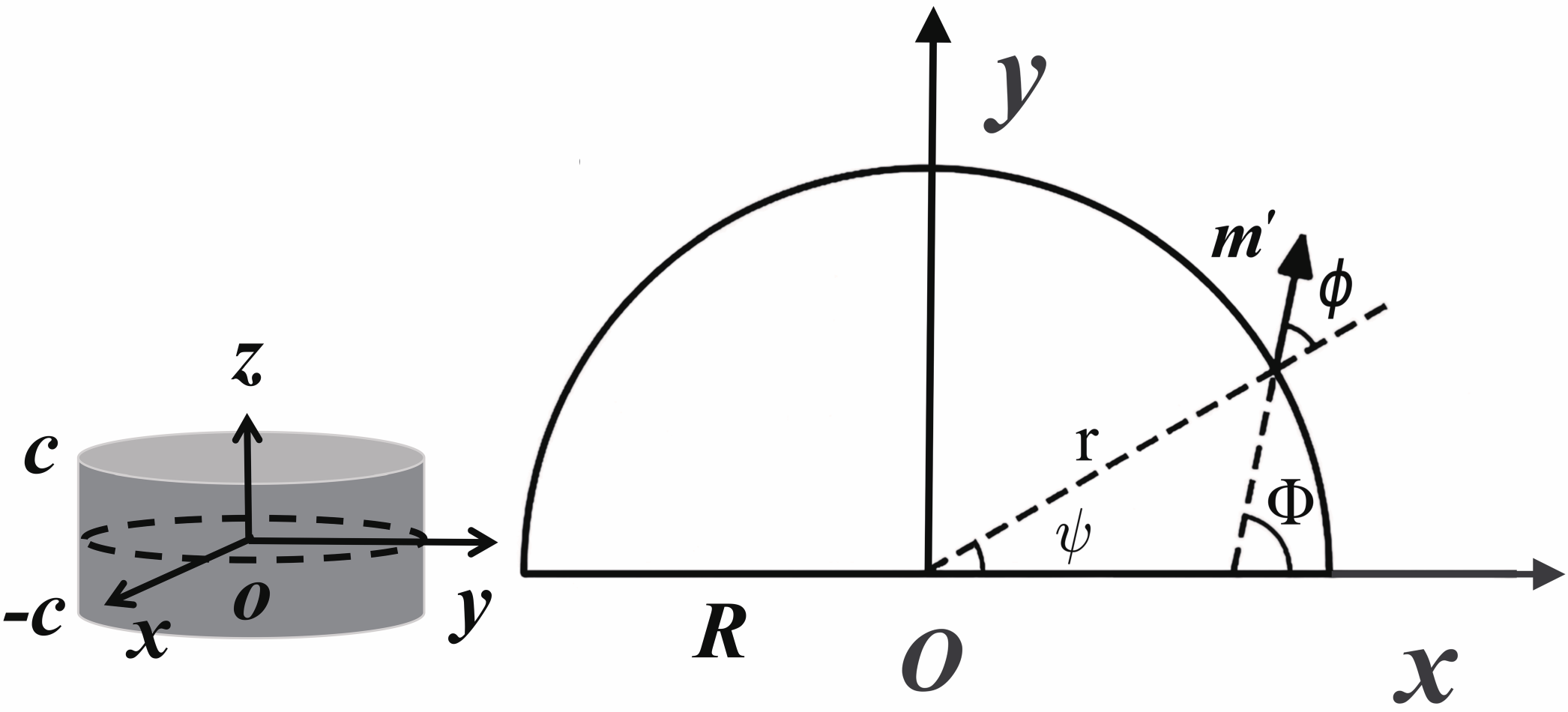}
\caption{In-plane projection $\boldsymbol{m}'$ of the unit magnetization vector $\boldsymbol{m}$ at position $\boldsymbol{r}$ in the $x$--$y$ plane, showing the azimuthal angle $\psi$, the magnetization azimuthal angle $\Phi$, and the twist angle $\phi$ of the magnetization azimuth relative to the azimuthal angle. The lower-left inset shows a 3D schematic of the simulated disk.}
\label{fig:angle_change}
\end{figure}

\begin{figure}[htbp]
\centering
\includegraphics[width=0.8\columnwidth]{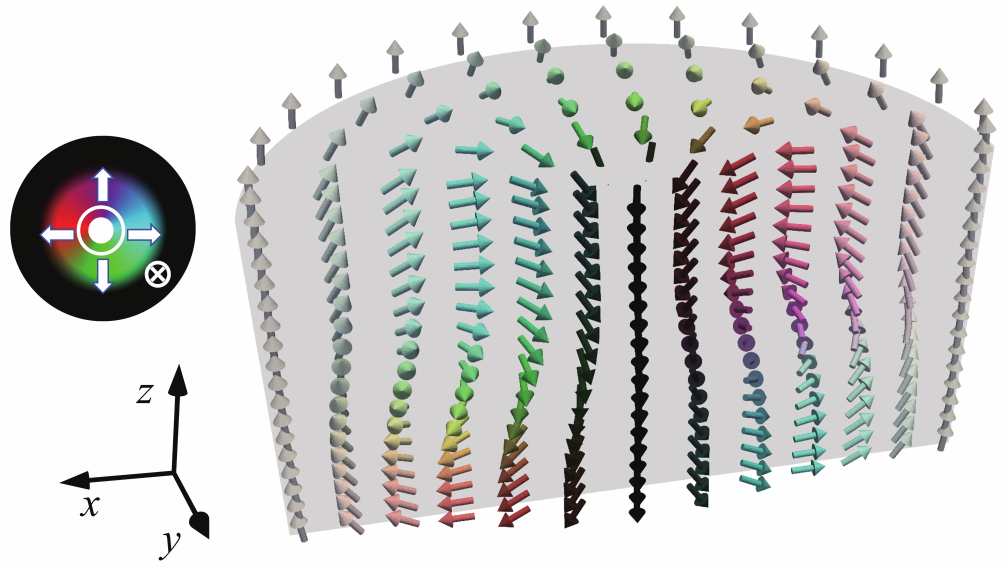}
\caption{Schematic cross section of the model for $\varphi=\pi/2$ (fully twisted, standard N\'eel-type skyrmions at both ends), $\sigma=1$ (left-handed central Bloch skyrmion), and $p=1$, which tunes the position of the skyrmion domain wall where $m_z=0$. The color encodes the magnetization orientation according to the color wheel in the upper-left corner; the lower-left inset shows the disk's 3D coordinate system.}
\label{fig:model}
\end{figure}

\begin{figure}[htbp]
\centering
\includegraphics[width=0.7\columnwidth]{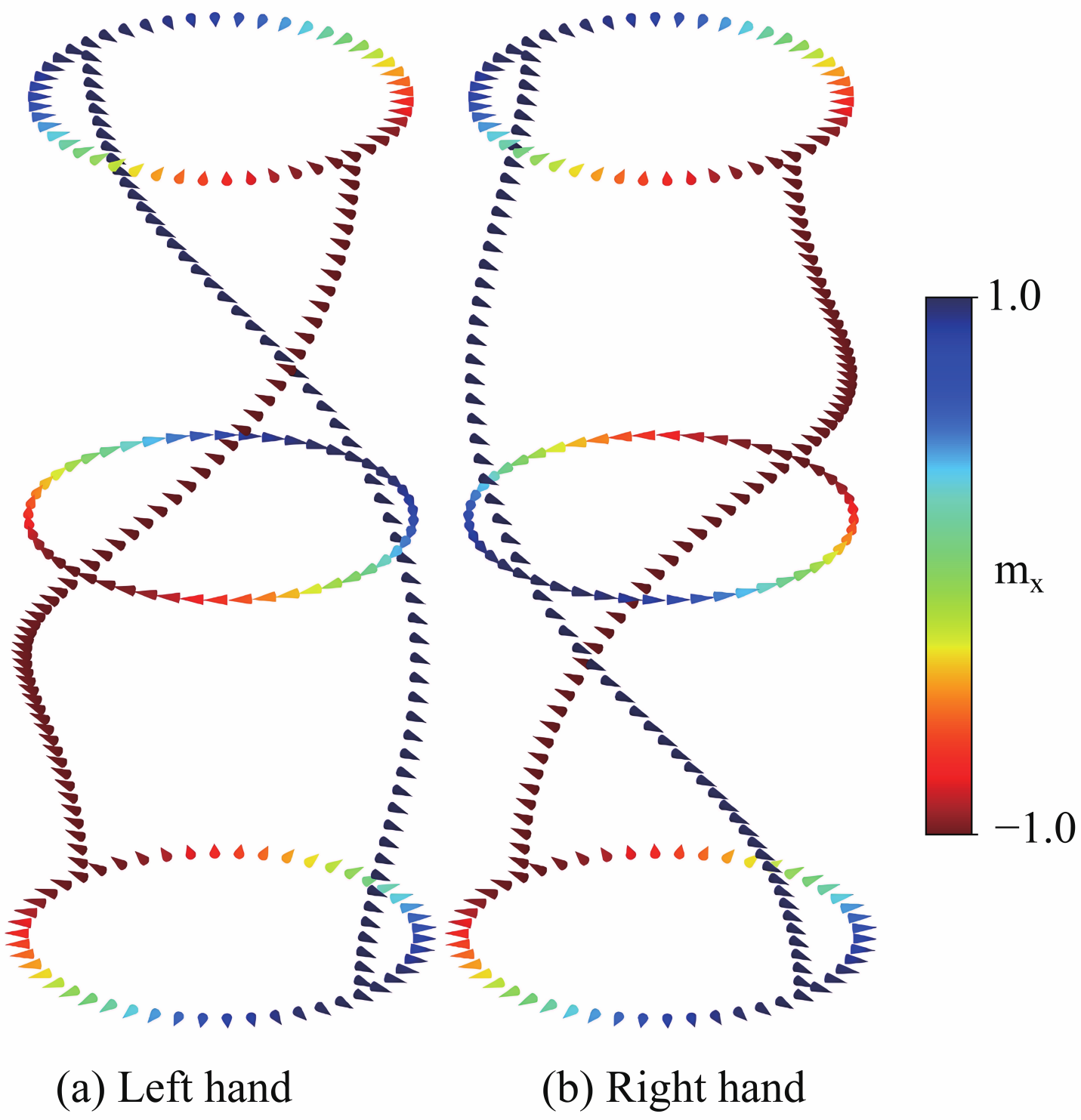}
\caption{Helicity twist for the two senses of midplane Bloch circulation: (a) left-handed ($\sigma=+1$) and (b) right-handed ($\sigma=-1$). Viewed from $+z$ toward the origin, the in-plane
magnetization at a fixed wall azimuth rotates counterclockwise in (a) and clockwise in (b) as the layers are followed from the top surface ($z=+c$) to the bottom surface ($z=-c$). Color denotes
the magnetization component $m_x$.}
\label{fig:left-right}
\end{figure}

We evaluate the demagnetization energy from the magnetic charges. For a magnetization distribution $\boldsymbol{M}$, the magnetic charge density is $\rho_m=-\nabla\cdot\boldsymbol{M}$. For the ansatz of Eq.~\eqref{eq:m-ansatz}, the volume magnetic charge density is \eqref{eq:rho-m}
and the surface normalized magnetic charges are $\tilde{\sigma}_{\pm}=\pm \hat{z}\cdot\boldsymbol{m}|_{z=\pm c}$ again:
\begin{equation}
\tilde{\sigma}_+=\cos\Theta(r),\qquad
\tilde{\sigma}_-=-\cos\Theta(r).
\label{eq:sigma-m}
\end{equation}
Since $\cos\phi(z)=\sin[\varphi\sin(\pi z/2c)]$ is odd in $z$, the volume charge density is antisymmetric about the midplane, while the surface charges are antisymmetric between the two faces.

The exchange energy follows from $E_{\mathrm{ex}}=A\int|\nabla\boldsymbol{m}|^2\,d^3r$. With $|\nabla\boldsymbol{m}|^2=\Theta'(r)^2+\sin^2\Theta/r^2+\sin^2\Theta\,\phi'(z)^2$, the integrals over $r$ and $z$ separate, giving
\begin{equation}
E_{\mathrm{ex}}=2\pi^3 c A\,p+\frac{4\pi c A\,I_0}{p}+\frac{A\pi^3 I(p)}{2c}\,\varphi^2,
\label{eq:Eex}
\end{equation}
where
\begin{equation}
I_0=\int_0^1\frac{\sin^2(\pi u)}{u}\,du,\qquad
I(p)=\int_0^R \sin^2\Theta(r)\,r\,dr.
\label{eq:I-defs}
\end{equation}
The uniaxial anisotropy energy is
\begin{equation}
E_{\mathrm{ani}}=\int_V K_u\sin^2\Theta\,dV=4\pi c K_u\,I(p).
\label{eq:Eani}
\end{equation}

The demagnetization energy can be written as
\begin{equation}
E_{\mathrm{dem}} = \frac{\mu_0}{8\pi} \iint
\frac{\rho_m(\boldsymbol r)\rho_m(\boldsymbol r')} {|\boldsymbol r-\boldsymbol r'|} \,d^3r\,d^3r',
\label{eq:Edem-charge}
\end{equation}
where the volume and surface charges are understood as a combined distribution. Separating the top and bottom surfaces gives
\begin{equation}
\begin{split}
E_{\mathrm{ss}} &= \frac{\mu_0}{8\pi} \Bigg[
\int_{S_+}\!\!\int_{S_+} \frac{\sigma_{m,+}\sigma_{m,+}'} {|\boldsymbol r-\boldsymbol r'|} \,dS\,dS' \\ &\quad+ \int_{S_-}\!\!\int_{S_-} \frac{\sigma_{m,-}\sigma_{m,-}'} {|\boldsymbol r-\boldsymbol r'|} \,dS\,dS'
\\ &\quad+ 2\int_{S_+}\!\!\int_{S_-} \frac{\sigma_{m,+}\sigma_{m,-}'}
{|\boldsymbol r-\boldsymbol r'|} \,dS\,dS' \Bigg].
\end{split}
\label{eq:Ess-general}
\end{equation}
The factor of 2 multiplies only the two equivalent cross terms. With the azimuthal integration performed, Eq.~\eqref{eq:Ess-general} reduces to the expression given below:
\begin{equation}
\begin{split}
E_{\mathrm{ss}} &= 2\mu_0M_s^2 \int_0^R\!\!\int_0^R \cos\Theta(r)\cos\Theta(r')\,r r'\,dr\,dr'
\\ &\times \left[ \frac{K(k_{\mathrm{same}})}{r+r'} - \frac{K(k_{\mathrm{sep}})}
{\sqrt{(r+r')^2+(2c)^2}} \right].
\end{split}
\label{eq:Ess}
\end{equation}
where
\begin{equation}
k_{\mathrm{same}}^2=\frac{4rr'}{(r+r')^2},\qquad
k_{\mathrm{sep}}^2=\frac{4rr'}{(r+r')^2+(2c)^2}.
\label{eq:k-defs}
\end{equation} 
The complete elliptic integral is defined by
\begin{equation}
K(k)= \int_0^{\pi/2} \frac{d\vartheta} {\sqrt{1-k^2\sin^2\vartheta}}.
\label{eq:K-def}
\end{equation}
The modulus and the parameter must not be interchanged. The first kernel accounts for interactions within each face and the second for interactions between the two faces. The charge on the lower face is the negative of that on the upper face at the same radius. The cylindrical sidewall carries no charge because $m_r(R,z)=0$.

The surface$-$volume charge interaction energy is
\begin{equation}
\begin{split}
& E_{\mathrm{sv}}=-4\mu_0 M_s^2\int_0^R r\,dr\,\cos\Theta(r)
\\ & \times \int_0^R r'\,dr'\,f(r')\int_0^c dz'\,\cos\phi(z')\\
& \times\left[\frac{K(k_+)}{\sqrt{(r+r')^2+(c-z')^2}}
-\frac{K(k_-)}{\sqrt{(r+r')^2+(c+z')^2}}\right],
\end{split}
\label{eq:Esv}
\end{equation}
with
\begin{equation}
k_\pm=\sqrt{\frac{4rr'}{(r+r')^2+(c\mp z')^2}}.
\label{eq:kpm}
\end{equation}
Finally, the volume--volume dipolar interaction energy is
\begin{equation}
\begin{split}
&E_{\mathrm{vv}}=2\mu_0 M_s^2\int_0^R dr\int_0^R dr'\int_0^c dz\int_0^c dz'\\
&\times F(r)F(r')\cos\phi(z)\cos\phi(z')\\
&\times\left[\frac{K(k_-)}{\sqrt{(r+r')^2+(z-z')^2}}
-\frac{K(k_+)}{\sqrt{(r+r')^2+(z+z')^2}}\right],
\end{split}
\label{eq:Evv}
\end{equation}
where $F(r)=r\,f(r)$ and
\begin{equation}
k_\pm=\sqrt{\frac{4rr'}{(r+r')^2+(z\pm z')^2}}.
\label{eq:kpm2}
\end{equation}
The prefactors in Eqs.~\eqref{eq:Ess}--\eqref{eq:Evv} follow from Eq.~\eqref{eq:Edem-charge} after the azimuthal integrations and the use of the odd symmetry of $\cos\phi(z)$ to fold the $z$ and $z'$ integrations onto the interval $[0,c]$.

Let $g(r)=\cos\Theta(r)$, and extend $g$ and the volume-charge profile $f$ by zero outside the disk. The two-dimensional Fourier
transform of the Coulomb kernel $1/(4\pi|\boldsymbol r-\boldsymbol r'|)$ is $e^{-k|z-z'|}/(2k)$, where $k$ is the in-plane wave number.
For $s(z)=\sin(\pi z/2c)$ and fixed $k>0$, the axial factors obey
\begin{align}
\int_{-c}^{c}s(z)\bigl[e^{-k(c-z)}-e^{-k(c+z)}\bigr]\,dz&\rightarrow \frac{2}{k},\\
\int_{-c}^{c}\!\!\int_{-c}^{c}s(z)s(z')e^{-k|z-z'|}\,dz\,dz'&\sim \frac{2c}{k}.
\end{align}
To express the remaining radial integrals, define $-\nabla_\perp^2 u = f$. Since $\int_0^R rf(r)\,dr=[r\sin\Theta(r)]_0^R=0$, the radial solution
may be chosen to vanish outside the disk. Inside the disk,
\begin{equation}
u'(r)=-\sin\Theta(r),\qquad u(r)=\int_r^R\sin\Theta(r')\,dr'.
\end{equation}
With $D_m=\mu_0M_s^2$, the limiting coefficients are
\begin{align}
S_\infty(p)&=2\pi D_m\int_0^R r\,g(r)u(r)\,dr,\\K_\infty(p)&=\pi D_m\int_0^R r[u'(r)]^2\,dr=\pi D_m I(p)>0.
\end{align}
$S_\infty$ has units of energy and $K_\infty$ has units of energy per length. The sign of the surface--volume cross term is determined
by the radial integral defining $S_\infty$.

For a uniform external field $\boldsymbol H_{\mathrm{ext}}=H_z\hat{\boldsymbol z}$, the Zeeman energy is $E_{\mathrm{Zee}}(p,H_z) = -\mu_0M_sH_z\int_V m_z\,dV$.
Then $B_{\text z}=\mu_0H_z$ and
\begin{equation}
E_{\mathrm{Zee}}(p,B_{\text z}) = 4\pi c\,M_sB_{\text z} \int_0^R \cos\left[\pi\left(\frac rR\right)^p\right]r\,dr. \label{eq:Ezee}
\end{equation}
Together, Eqs.~\eqref{eq:Eex}--\eqref{eq:Evv} and \eqref{eq:Ezee} define the model energy functional $E_{\mathrm{tot}}(\varphi,p)$ minimized in Sec.~\ref{sec:asymptotics}.

\section{Hopf index under the polar-angle transformation}\label{app:hopf}
To calculate the topological evaluation of the Hopf index, we examine the implications of the trial magnetization in Eq.~\eqref{eq:m-ansatz}. The physical magnetization has standard spherical angles $\theta_{\mathrm{phys}}(r)=2\pi-\Theta(r)$ and $\Phi_{\mathrm{phys}}(\psi,z)=\psi+\phi(z)+\pi\pmod{2\pi}$. Using the antipodal reference field $-\boldsymbol{m}$ with
$(\bar\theta,\bar\Phi)=(\Theta-\pi,\psi+\phi)$ leaves the Whitehead integrand invariant and yields the reduced axisymmetric relation $Q_{\mathrm{H}}=-\sigma\varphi/\pi$ in Eq.~\eqref{eq:QH-final}. For $\sigma=-1$ the central Bloch core is right-handed ($Q_{\mathrm{H}}>0$), whereas for $\sigma=+1$ it is left-handed ($Q_{\mathrm{H}}<0$), consistent with the sign distribution in \figref{fig:QH}.

In our 3D micromagnetic data, we evaluate the emergent magnetic field $\boldsymbol{B}_e$ with components
\begin{equation}
B_e^i = \frac{1}{8\pi}\varepsilon^{ijk}\, \boldsymbol{m}\cdot(\partial_j\boldsymbol{m}\times\partial_k\boldsymbol{m}),
\label{eq:Be-def}
\end{equation}
computed on the finite-difference mesh using the five-point stencil of Ref.~\cite{Knapman2025}, noting that $\boldsymbol{B}_e=\boldsymbol{F}/(8\pi)$ absorbs the factor of $1/(8\pi)$, so that $\int B_{e,z}\,dx\,dy=Q(z)$
matches Eq.~\eqref{eq:Qz}. For smooth unit-norm textures without Bloch-point singularities, $\boldsymbol{B}_e$ is solenoidal; we therefore compute the emergent monopole density
\begin{equation}
\rho_e = \nabla\cdot\boldsymbol{B}_e \label{eq:rho-emergent}
\end{equation}
and track $\|\nabla\cdot\boldsymbol{B}_e\|$ across the grid as a direct quality check of the discretized emergent field.

We then evaluate the Whitehead integral in Coulomb gauge,
\begin{equation}
Q_{\mathrm{H}} = -\int \boldsymbol{A}\cdot\boldsymbol{B}_e\,dV,
\qquad
\nabla\times\boldsymbol{A}=\boldsymbol{B}_e,
\qquad
\nabla\cdot\boldsymbol{A}=0,
\label{eq:whitehead}
\end{equation}
where the vector potential $\boldsymbol{A}$ is obtained via the 3D fast Fourier transform (FFT) from $\tilde{\boldsymbol{A}}(\boldsymbol{k})= i\,\boldsymbol{k}\times\tilde{\boldsymbol{B}}_e(\boldsymbol{k})/|\boldsymbol{k}|^2$
for $\boldsymbol{k}\neq\boldsymbol{0}$ and $\tilde{\boldsymbol{A}}(\boldsymbol{0})=\boldsymbol{0}$. To apply the FFT solver to the finite nanodisk, the cylinder is embedded in an exterior vacuum region with uniform background magnetization $\boldsymbol{m}=\hat{\boldsymbol{z}}$ (outside which $\boldsymbol{B}_e=\boldsymbol{0}$),
and convergence of $Q_{\mathrm{H}}$ is verified against both cell-size refinement (see Appendix~\ref{app:sim}) and the exterior padding/boundary prescription.

Because an open cylinder of finite thickness $t_N$ carries nonzero emergent flux through its top and bottom faces ($z=\pm c$), $Q_{\mathrm{H}}$ in an open geometry is not topologically quantized independent of boundary
conditions: in particular, the limiting half-integer magnitude $|Q_{\mathrm{H}}|=1/2$ of a fully twisted hybrid tube depends explicitly on how the open faces and exterior region are closed in the Coulomb-gauge construction~\cite{Parker2024,Knapman2025}. Applying the identical embedding and Coulomb-gauge FFT evaluation to both the simulated states and the variational reference fields ensures a consistent comparison across the
sampled $(B_z,t_N)$ plane.

\bibliography{Refs-Fe3Sn2}

\end{document}